%% file: neurips_2026.tex
\documentclass{article}

\usepackage{graphicx} 

\usepackage[dblblindworkshop, final]{neurips_2026}
\workshoptitle{AI and the Self}

\usepackage[utf8]{inputenc} 
\usepackage[T1]{fontenc}    
\usepackage{hyperref}       
\usepackage{url}            
\usepackage{booktabs}       
\usepackage{amsfonts}       
\usepackage{nicefrac}       
\usepackage{microtype}      
\usepackage{xcolor}         

\title{Seeking the Human in Responsible AI}

\author{
  Teresa Scantamburlo \\
  Department of Mathematics, Informatics and Geosciences\\
  Via Economo, 12/3\\
  34123 Trieste (Italy) \\
  \texttt{teresa.scantamburlo@units.it} \\
}

\begin{document}

\maketitle

\begin{abstract}
Responsible AI is committed to translating ethical principles into practice through technical methods, measurements and governance mechanisms. Yet these efforts share a common blind spot: the moral development of those who design, deploy and use AI systems. In this paper, I contend that Responsible AI ultimately depends not only on external ethical procedures, but also on fostering the moral agency of human actors. I support this position by examining how prevailing approaches, both principled and engineering-based, overlook the human capacities that underpin ethical judgment, and propose theoretical and practical directions for recentring Responsible AI around human moral development.
\end{abstract}

\section{Introduction}
\label{intro}

Responsible AI has prompted an impressive body of work on ethical principles, governance mechanisms, risk management frameworks and technical tools. Comparatively less attention has been devoted to cultivating the moral capacities of the people who design, deploy and use AI systems, hereafter referred to as AI actors\footnote{Drawing on \citet{OECD2019Rec}, I use the term \emph{AI actors} broadly to refer to individuals involved in the AI system lifecycle, including those who design, develop, deploy, or operate AI systems.However, the implications of this position for different AI actors and their respective roles would require a separate discussion.}.
In present AI ethics research and policies the human role is either too abstract, i.e. broadly framed in terms of general principles like human dignity, or too narrow, i.e. reduced to that of a user, consumer, or bearer of interests. This position paper reconsiders the meaning and implications of human moral agency for AI research and practice.

Whether through oversight mechanisms, participatory approaches, or value-based design, current approaches primarily seek to improve AI systems by designing better procedures and organizational processes. Yet they leave comparatively underexplored a different question: how can the moral reflection and deliberation of the people expected to exercise ethical judgment within these processes be cultivated? I argue that Responsible AI cannot be achieved through ethical procedures alone; it also requires cultivating the moral agency of AI actors.

To develop this position, I first examine the Responsible AI landscape and identify the limitations that motivate a renewed attention to human moral agency. Drawing on philosophical insights and existing AI ethics scholarship, I then outline theoretical and practical directions for cultivating moral agency and recovering the deeper meaning of human responsibility in AI innovation.


\section{The current landscape of Responsible AI}
\label{landscape}
For this paper, I distinguish two broad approaches to Responsible AI: the \textbf{principled} and the \textbf{engineering} approach. Although not intended to be exhaustive, this classification builds on the well-established distinction between the ``what'' and the ``how'' of AI ethics \cite{morley2020initial}. The principled approach is concerned with the core values and principles that should guide the development and use of AI systems. The engineering approach, in turn, focuses on how these principles can be translated into practice through design methods and engineering processes. In what follows, I examine both approaches by discussing their main characteristics, the criticisms they have attracted, how the field has responded, and what remains missing from the current debate.

\subsection{The principled approach}
\label{principled}
A common approach to AI ethics is to consider high-level principles describing the desirable properties of an AI system or its operations \citep{Prem2023-PREATE}. Principles can take the form of guidelines and recommendations \citep{EC_guide, ieee_guide, council2017statement} and, while some are not new to the computer science community\footnote{Ethical issues are not new in computing; see \cite{Mason1986} for an example of an early ethical framework.}, they have proliferated across organizations worldwide \citep{AIethicsLab2020}.

Reviews of this extensive body of literature have identified common themes such as transparency, justice and fairness, non-maleficence, responsibility, and privacy \citep{jobin2019global,fjeld2020principled}.  
However, despite their popularity, the principled approach to AI ethics has also faced criticism within the AI community. One of the main concerns regards the lack of practical guidance \citep{mittelstadt2019principles}.
Because ethical principles are necessarily broad enough to apply across different situations, they may offer little guidance for the concrete decisions faced by AI practitioners. 
Moreover, when applied to concrete cases they may conflict with one another since different people and situations may lead to different interpretations \citep{Whittlestone2019, Prem2023-PREATE}.For example, AI systems for early disease detection may require balancing public benefit against data privacy.
Finally, another challenge for the principled approach lies in the absence of a common overarching goal comparable to medicine's commitment to patient health. As Mittelstadt notes, ``Comparable solidarity cannot be taken for granted'' in AI \citep{mittelstadt2019principles}.

To overcome these limitations, scholars advocated moving from principle to practice \citep{morley2020initial} and translate high-level concepts into low-level requirements.\citep{mittelstadt2019principles}. This shift has inspired proposals to embed ethical principles more closely within AI development, for example by anticipating value conflicts during system design \citep{Whittlestone2019} or by promoting forms of `microethics' that focus on everyday engineering decisions \citep{hagendorff2020ethics}. More broadly, these efforts have led to the development of a wide range of practical methods - including documentation frameworks, checklists, standards, auditing procedures, and design methodologies - aimed at improving specific stages of the AI lifecycle \citep{Prem2023,gebru2021datasheets,bender2018data}.
Although these proposals differ in scope and methodology, they share a common objective: improving AI systems by modifying technical artefacts, development processes, or organizational practices. Because their primary focus is on technical implementation and measurable outcomes, I refer to this family of approaches as the engineering approach.

\subsection{The engineering approach}
\label{engineering}

The engineering approach is characterized by its aim to bring about tangible changes in AI development. It complements, rather than opposes, the principled approach by providing AI developers with tools and methods to translate ethical principles into practice, as reflected in expressions such as ``operationalizing'' or ``implementing'' principles \citep{canca2020}\footnote{While recommendations for integrating ethics into AI development have multiplied in recent years, efforts to embed ethical reasoning directly into AI systems through the field of machine ethics have been underway since the early 2000s \citep{anderson2004towards}. A discussion of the relationship between machine ethics and contemporary Responsible AI lies beyond the scope of this article. Here, I simply note that both reflect a broader tradition of addressing ethical concerns through technical means.}.

Systematic analyses of ethical tools suggest that most efforts have concentrated on a limited set of principles, such as fairness, explainability, and privacy, while placing less emphasis on aspects like governance and environmental costs \citep{morley2020initial, Prem2023}. Popular examples include fairness metrics \citep{garg2020fairness, castelnovo2022clarification}, privacy-preserving techniques \citep{al2019privacy, liu2021machine}, and explainable AI techniques \citep{ali2023explainable, dwivedi2023explainable}. One explanation is that these principles are often treated as properties of the AI system itself rather than of the broader sociotechnical context in which it operates \citep{Selbst2019} — a perspective that closely aligns with problem-solving practices of AI researchers \citep{Green2020, Scantamburlo2021}.

While a more practical approach can help situate ethics within AI development, researchers have expressed concerns about reducing ethics to a purely technical problem \citep{Selbst2019,hagendorff2022blind}. In this sense, the engineering approach may foster technological solutionism \citep{Morozov2013}, by overemphasizing isolated technical challenges at the expense of broader concerns, such as power imbalances associated with deploying automated systems, as well as the more fundamental question of whether such systems should be built at all \citep{powles2018seductive}. Also, an exclusive focus on technical solutions may exclude those without technical skills, ``drawing a narrow circle of who can or should adjudicate ethical concerns around AI'' \citep{greene2019better}.

In response to these criticisms, researchers have called for expanding the disciplinary boundaries of computer science \citep{lindgren2023beyond} and have drawn on perspectives from fields such as Science and Technology Studies (STS) \citep{Selbst2019} and legal theory \citep{Green2020}. Taken together, these proposals seek to situate ethical issues within a broader sociotechnical context that accounts for the complexity of real-world settings. In practice, this has led to greater attention to stakeholders, the values and assumptions embedded in AI systems, and design approaches such as participatory and value-sensitive design.
While these developments broaden the scope of AI ethics beyond technical solutions, concerns about reducing values to practical heuristics or personal preferences \citep{Reijers2019} raise questions about their contribution to cultivating AI actors' moral capacities.


\subsection{What are we still overlooking in Responsible AI?}
\label{missing}
The debates outlined above highlight important gaps in Responsible AI: between principles and practice, and between technical interventions and their broader social context. Yet these gaps point to a deeper omission: despite important contributions from virtue ethics and related scholarship \citep{vallor2016technology}, the cultivation of human moral agency has received comparatively limited attention within Responsible AI.
What remains underexplored, in particular, is what it means, both conceptually and practically, {\bf to engage AI actors not merely as domain experts, but, more fundamentally, as moral agents} who deliberate and make choices. This turns attention toward questions of meaning, rather than procedures; for example: What constitutes authentic ethical reflection? How can AI actors become more aware of the values that guide their choices? How do they develop the capacity to discern what matters more deeply?

This perspective differs from the ``translation'' advocated by critics of the principled approach and carried out through engineering practices. 
In prevailing approaches, ethical principles are translated into practice through the mediation of {\bf external tools} and methods that shape human ethical assessment. This type of mediation, such as that offered by toolboxes and dashboards \citep{AIethicsLab2020}, while valuable, may also shift attention away from the personal capacities and dynamics that underpin ethical reflection and judgment \citep{ricoeur1990, scantamburlo2023little}. 
Not surprisingly, even value-conscious design approaches may offer limited support for personal and collective moral discernment if they are understood primarily as forms of conceptual engineering \citep{Veluwenkamp2023} or empirical investigation \citep{Ferrario2023}. 

Here, I posit the need to attend to another set of ``instruments'': those rooted in the {\bf inner moral life and experience} of individuals, and in the anthropological aspects of moral decisions.
I refer to these collectively as the moral capacities that sustain ethical judgment, including motivations and desires, attention, moral imagination, and practical wisdom. If ethical judgment depends not only on external procedures but also on the capacities of those exercising them, Responsible AI must refocus attention on human moral agency and its cultivation.

Understanding these implications requires a richer conception of human action, expressed by the classical distinction between \emph{facere} (making) and \emph{agere} (acting). Whereas making is evaluated by the quality of what is produced, acting is evaluated by the kind of person one becomes through action. Cultivating moral agency therefore concerns not only producing ethically desirable AI systems, but also forming the capacities through which AI actors deliberate and act well. Mounier reformulates this distinction as one between \emph{economic} and \emph{ethical} action \citep{Mounier1952}. Economic action is oriented towards effectiveness in organizing and transforming the external world; ethical action is oriented towards the formation of the person, whose measure lies not much in what is achieved but most importantly in authenticity and moral growth.

\section{Towards a moral cultivation of AI actors} 
\label{moral_cultivation}
Human moral agency is a profound philosophical concept, and a full account of it is beyond the scope of this article. Building on the gap identified above, I outline instead the theoretical and practical trajectories for its deeper understanding and cultivation within Responsible AI.

\subsection{Theoretical trajectory: Agency as self-development} 
\label{theoretical}
Responsible AI should be re-centred around a concept of moral agency as a process of self-development — that is, of becoming one's authentic self. This means reconsidering principles (such as justice or honesty) not as pre-defined, neutral values, but as ends (\emph{telos}) reflecting the type of excellence (i.e., virtues) we honor \citep{sandel2009justice}. This resonates with Charles Taylor's distinction between weak and strong evaluation: ``in the first case [...] we are concerned with outcomes; in the second, strong evaluation, with the quality of our motivation.''\citep{taylor1985human}. These two forms of evaluation reflect distinct ways of thinking: \emph{weak evaluation} involves weighing alternatives and balancing trade-offs, while \emph{strong evaluation} entails qualitative distinctions examining ``the different possible modes of being of the agent.''\citep{taylor1985human}. Therefore, following Taylor, I argue that human moral agency lies in the capacity to articulate the motives of one's action in terms of the kind of life that action expresses and sustains.   

As \citet{Dai2024} already noticed, the idea of strong evaluation pushes the community of AI beyond common mechanistic or utilitarian-based conceptualizations of agency. It calls for qualitative contrasts among incommensurable alternatives rather than quantifying satisfaction or maximizing utility. 
This would expand Responsible AI from assessing the ethical properties of AI systems to assessing the moral quality of the human agency through which those systems are designed, deployed, and used.
Consider, for example, the spread of AI-supported learning in educational institutions. From a strong evaluation perspective, before assessing relevant trade-offs such as those between accuracy or fairness, or student autonomy and delegation to AI, it would be more urgent to evaluate the motives for building such system (\emph{What vision of learning and growth does this system embody? What kind of learner, and what kind of educator, does it presuppose as worth becoming?})
Language plays a central role in the development of moral capacities  because it enables people to articulate and critically examine their values, aspirations, emotions, and motivations. As Taylor argues, ``we are self-interpreting animals''\citep{taylor1985human}.
Yet the ability to articulate the moral self — desires, emotions, beliefs, personal and community narratives — is a continuous process, one that should be cultivated and refined across all contexts of life, including research and business\footnote{To further examine the importance to cultivate engineers' moral emotions and sensitivity in their work see \citep{roeser2012emotional}}. For this reason, cultivating the capacity for articulating and communicating strong evaluations is central to the development of richer moral capacities.

\subsection{Practical trajectory: Articulating moral evaluation} 
\label{practical}
The very idea of moral cultivation reminds us that judgment and reflection must be practiced, not as isolated efforts, but as regular individual and collective activities. In contexts of AI development and use, this can take place through training sessions or reflective-design activities that provide structured opportunities for reflection and deliberation. Promising starting points can be found in Human-Computer Interaction and related fields, including workshop-based approaches using scenarios and reflective prompts to scaffold reasoning about values and responsible choices in emerging technologies \citep{Hurtig26, Eggink2022}. Other possibilities include metacognitive interventions \citep{herzog2025boosting, friedland2023beyond} and capability-based assessments aimed at stimulating moral attention in AI actors' everyday decisions \citep{graves2025capability}.

These approaches provide promising starting points, but a perspective centred on moral cultivation changes what such activities should attend to and how their contribution should be understood. In particular, I highlight two implications of the theoretical trajectory outlined above. First, language should be understood as constitutive of strong evaluation (as suggested by \cite{taylor1985human}), rather than merely as an instrument for expressing ethical judgments. Articulating distinctions among desires, motivations, emotions, and aspirations is part of the process through which AI actors make explicit and critically examine what matters to them and why. Practical activities should therefore create conditions for such articulation, for example by allowing adequate time for introspection, expression, and mutual listening. This also raises a specific question for AI-mediated reflection: if language is itself constitutive of strong evaluation, outsourcing the formulation of reflections to LLMs may interfere with the very capacity such activities seek to cultivate. The role of LLMs should therefore be examined not only in terms of the quality of their outputs, but also in terms of their effects on actors' capacities for articulation and discernment.

Second, moral cultivation should prioritize the quality of the reflective process rather than its convergence on a predefined solution. Ethical reflection should remain open to self-examination and dialogue with others, rather than being reduced to identifying a remedy for a given ethical problem. This does not replace efforts to address concrete harms; it complements them by attending to how AI actors arrive at ethical judgments and how those judgments may evolve through reflection and dialogue. Such a process also resists translating moral development into another engineering standard with a clear-cut, measurable outcome. What is ultimately at stake is not so much the effectiveness of a methodology as the quality and authenticity of a process of self-understanding and mutual understanding.

\begin{figure}[htbp]
    \centering
    \includegraphics[
        width=\linewidth,
        height=0.60\textheight,
        keepaspectratio,
        angle=-90
    ]{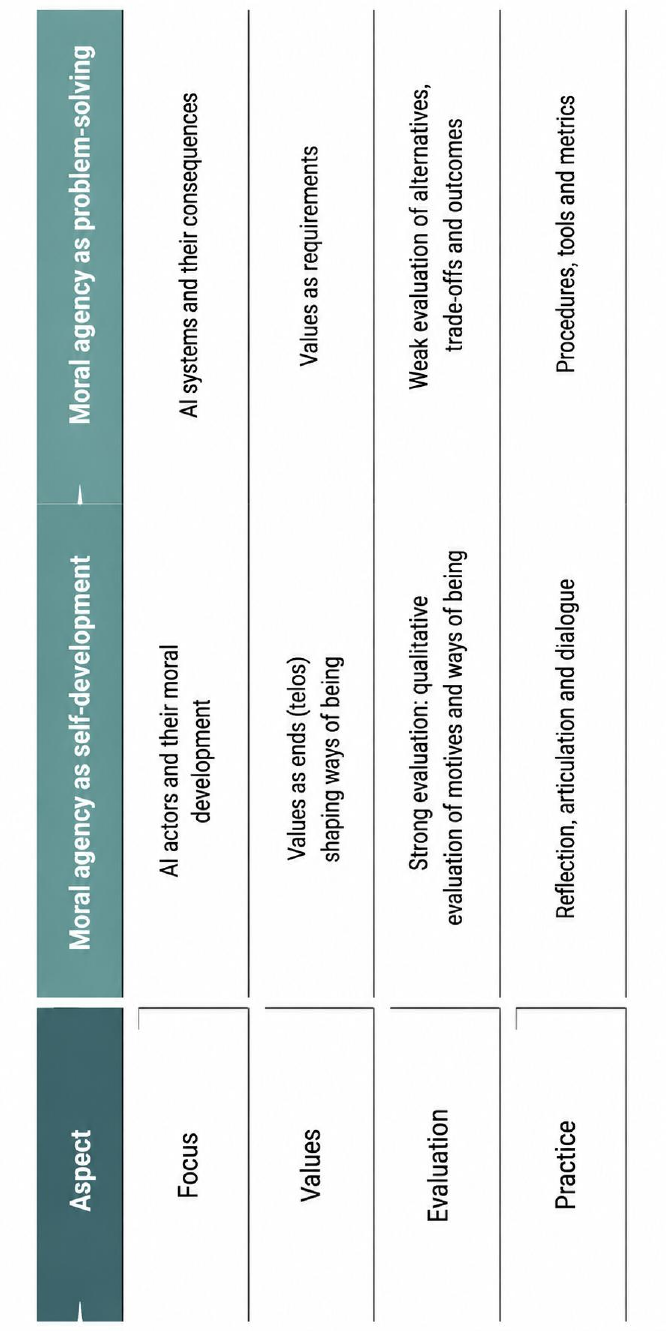}
    \caption{Contrasting moral agency as self-development with the predominant problem-solving orientation in Responsible AI.}
    \label{fig:agency}
\end{figure}

Figure~\ref{fig:agency} synthesizes these trajectories, showing how a perspective of moral agency as self-development can complement the predominant problem-solving orientation in Responsible AI.

\subsection{Challenges}
\label{challenges}
Embedding practices of moral evaluation into AI development and operation can be challenging, particularly in contexts driven by high productivity demands and fast-moving innovation \citep{do2023s}. Taking moral cultivation seriously also raises questions that have no straightforward answers. I highlight three that may provide directions for further research and practice.

\begin{enumerate}

\item {\bf Rethinking AI ethics education.} AI ethics education commonly develops knowledge about AI systems, the ethical issues they raise, and relevant policies, regulations, and possible remedies. A moral cultivation perspective calls for complementing this knowledge with greater attention to how AI actors themselves deliberate and act. The purpose is not primarily to provide objective knowledge about how human agency works, or to ``apply'' ethical theories to AI use cases, but to foster self-knowledge about how \emph{I} evaluate, decide, and act. This raises a fundamental question for AI ethics education: should its goal be only to equip AI actors to address ethical problems, or also to cultivate the moral capacities through which they understand and exercise their agency?

\item {\bf Moral cultivation resists straightforward measurement.} If moral cultivation concerns self-interpretation, articulation, and mutual understanding, assessing its development presents a particular difficulty. From a first-person perspective, how can AI actors assess the quality of their own strong evaluations? From an organizational perspective, how can institutions assess whether reflective practices actually support moral cultivation? Diaries, reflective prompts, feedback, questionnaires, or observation may provide useful indications, but none straightforwardly captures the development of moral agency. 
Some initial attempts have explored how moral cultivation might be supported through structured reflective practices, such as the moral exercises investigated in the context of human oversight of AI systems \citep{crafa2025exploring}. Further research could examine how such practices support moral reflection and self-development. The challenge is to determine what can meaningfully count as evidence of moral cultivation without reducing its assessment to standardized indicators.

\item {\bf Moral cultivation must account for different AI actors' roles.} What strong evaluation should attend to will partly depend on the role and responsibilities of the AI actor involved. Questions about what kind of learning and growth an AI tutoring system should promote, for instance, may concern those designing or governing the system differently from those implementing or using it. Yet moral cultivation should not be reserved for actors with greater decision-making power or for ethics specialists. Even those who cannot modify a system can critically examine the motivations and values embodied in the systems they help build or use. The challenge is therefore to determine which practices can be shared across roles and which should be adapted to different responsibilities and possibilities for action.

\end{enumerate}

\section{Conclusions}
\label{conclusions}

In this paper, I have argued that Responsible AI should complement current approaches with greater attention to the moral cultivation of human agency. The contribution is primarily conceptual: to draw attention to an underexplored dimension and outline preliminary directions for its development. This scope entails some limitations. The paper does not provide a comprehensive theory of moral agency, nor a systematic account of the philosophical traditions underpinning the view of agency as a process of self-development; both would require more extensive analysis. Moreover, while I have argued that moral cultivation should account for differences among AI actors, the paper does not investigate these role-specific differences empirically. Further situated work is needed to examine how moral evaluation takes place across different contexts and roles in AI development and use.

A final concern is that emphasizing moral cultivation might shift attention away from the structural and institutional conditions that shape Responsible AI. I do not see these dimensions as competing alternatives. Rather, cultivating moral agency strengthens the subjective and intersubjective dimensions of responsibility that enable meaningful participation in its institutional dimension. As \citet{gorgoni2021responsibility} argue, responsibility cannot be reduced to legal attribution or institutional procedures; it also depends on the agent's personal commitment and responsiveness to others. Institutional responsibility is therefore not opposed to moral cultivation but sustained by it. Cultivating moral agency is thus directed not only toward the development of individual AI actors, but also toward sustaining the shared practices and institutions on which Responsible AI ultimately depends.

\bibliographystyle{ACM-Reference-Format}
\bibliography{Biblio}

\newpage
\input{checklist.tex}

\end{document}

%% file: checklist.tex
\section*{NeurIPS Paper Checklist}

\begin{enumerate}

\item {\bf Claims}
    \item[] Question: Do the main claims made in the abstract and introduction accurately reflect the paper's contributions and scope?
    \item[] Answer: \answerYes{} 
    \item[] Justification: The following claims are well reflected in specific manuscript sections and subsections: ``prevailing approaches, both principled and engineering-based, overlook the human capacities that underpin ethical judgment'' $\rightarrow$ section \ref{landscape}; [I] ``propose theoretical and practical directions for recentring Responsible AI around human moral development'' $\rightarrow$ section \ref{moral_cultivation}; ``Responsible AI cannot be achieved through ethical procedures alone; it also requires cultivating the moral agency of AI actors.'' $\rightarrow$ see section \ref{theoretical} and \ref{practical}

\item {\bf Limitations}
    \item[] Question: Does the paper discuss the limitations of the work performed by the authors?
    \item[] Answer: \answerYes{} 
    \item[] Justification: The paper explains limitations in section \ref{conclusions}  

\item {\bf Theory assumptions and proofs}
    \item[] Question: For each theoretical result, does the paper provide the full set of assumptions and a complete (and correct) proof?
    \item[] Answer: \answerYes{} 
    \item[] Justification: The paper explains the assumptions influencing the paper argument in section \ref{moral_cultivation}, in particular \ref{theoretical} 

    \item {\bf Experimental result reproducibility}
    \item[] Question: Does the paper fully disclose all the information needed to reproduce the main experimental results of the paper to the extent that it affects the main claims and/or conclusions of the paper (regardless of whether the code and data are provided or not)?
    \item[] Answer: \answerNA{} 
    \item[] Justification: the paper does not include experiments

\item {\bf Open access to data and code}
    \item[] Question: Does the paper provide open access to the data and code, with sufficient instructions to faithfully reproduce the main experimental results, as described in supplemental material?
    \item[] Answer: \answerNA{} 
    \item[] Justification: the paper does not include experiments

\item {\bf Experimental setting/details}
    \item[] Question: Does the paper specify all the training and test details (e.g., data splits, hyperparameters, how they were chosen, type of optimizer) necessary to understand the results?
    \item[] Answer: \answerNA{} 
    \item[] Justification: the paper does not include experiment

\item {\bf Experiment statistical significance}
    \item[] Question: Does the paper report error bars suitably and correctly defined or other appropriate information about the statistical significance of the experiments?
    \item[] Answer: \answerNA{} 
    \item[] Justification: the paper does not include experiments.

\item {\bf Experiments compute resources}
    \item[] Question: For each experiment, does the paper provide sufficient information on the computer resources (type of compute workers, memory, time of execution) needed to reproduce the experiments?
    \item[] Answer: \answerNA{} 
    \item[] Justification: the paper does not include experiments.
    
\item {\bf Code of ethics}
    \item[] Question: Does the research conducted in the paper conform, in every respect, with the NeurIPS Code of Ethics \url{https://neurips.cc/public/EthicsGuidelines}?
    \item[] Answer: \answerYes{} 
    \item[] Justification: even though this research does not include human subjects or data-related practices, the works has been conducted in line with the ethical principles expressed in the NeurIPS Code of Ethics. 

\item {\bf Broader impacts}
    \item[] Question: Does the paper discuss both potential positive societal impacts and negative societal impacts of the work performed?
    \item[] Answer: \answerNA{} 
    \item[] Justification: the paper does not include empirical work with a societal impact.
    
\item {\bf Safeguards}
    \item[] Question: Does the paper describe safeguards that have been put in place for responsible release of data or models that have a high risk for misuse (e.g., pre-trained language models, image generators, or scraped datasets)?
    \item[] Answer: \answerNA{} 
    \item[] Justification: the paper does not include data or models posing a high risk for misuse 

\item {\bf Licenses for existing assets}
    \item[] Question: Are the creators or original owners of assets (e.g., code, data, models), used in the paper, properly credited and are the license and terms of use explicitly mentioned and properly respected?
    \item[] Answer: \answerNA{} 
    \item[] Justification: the paper does not use existing assets

\item {\bf New assets}
    \item[] Question: Are new assets introduced in the paper well documented and is the documentation provided alongside the assets?
    \item[] Answer: \answerNA{} 
    \item[] Justification: the paper does not release new assets

\item {\bf Crowdsourcing and research with human subjects}
    \item[] Question: For crowdsourcing experiments and research with human subjects, does the paper include the full text of instructions given to participants and screenshots, if applicable, as well as details about compensation (if any)? 
    \item[] Answer: \answerNA{} 
    \item[] Justification: the paper does not involve crowdsourcing nor research with human subjects.

\item {\bf Institutional review board (IRB) approvals or equivalent for research with human subjects}
    \item[] Question: Does the paper describe potential risks incurred by study participants, whether such risks were disclosed to the subjects, and whether Institutional Review Board (IRB) approvals (or an equivalent approval/review based on the requirements of your country or institution) were obtained?
    \item[] Answer: \answerNA{} 
    \item[] Justification: the paper does not involve crowdsourcing nor research with human subjects.

\item {\bf Declaration of LLM usage}
    \item[] Question: Does the paper describe the usage of LLMs if it is an important, original, or non-standard component of the core methods in this research? Note that if the LLM is used only for writing, editing, or formatting purposes and does \emph{not} impact the core methodology, scientific rigor, or originality of the research, declaration is not required.
    \item[] Answer: \answerNA{}. 
    \item[] Justification: the work presented in this paper does not involve LLMs as any important, original, or non-standard components.

\end{enumerate}